\documentclass[lettersize,journal]{IEEEtran}
\usepackage{amsmath,amsfonts,amssymb}
\usepackage{array}
\usepackage[caption=false,font=normalsize,labelfont=sf,textfont=sf]{subfig}
\usepackage{textcomp}
\usepackage{stfloats}
\usepackage{url}
\usepackage{graphicx}
\usepackage{cite}
\usepackage{xcolor}
\usepackage{booktabs}
\usepackage{multirow}
\graphicspath{{Figures/}{Figures/Supplementary/}}

\usepackage[resetlabels]{multibib}
\newcites{S}{Supplementary References}
\newcommand{\SNote}{Supplementary Note}
\newcommand{\SFig}{Supplementary Figure}
\newcommand{\STab}{Supplementary Table}
\makeatletter
\newcommand{\snote}[1]{\refstepcounter{section}\par\addvspace{1.4em}%
  {\noindent\Large\bfseries \SNote~\thesection: #1\par}\nobreak\vspace{0.5em}\@afterheading}
\newcommand{\ssubnote}[1]{\refstepcounter{subsection}\par\addvspace{0.9em}%
  {\noindent\normalsize\bfseries \thesubsection\quad #1\par}\nobreak\vspace{0.2em}\@afterheading}
\let\mb@citeS\citeS
\renewcommand{\citeS}[1]{{\def\@extra@b@citeb{@S}\mb@citeS{#1}}}
\newcommand{\SuppBibLabels}{%
  \def\@bibitem##1{\item\if@filesw\immediate\write\@auxout
    {\string\bibcite{##1@S}{\the\value{\@listctr}}}\fi\ignorespaces}%
  \def\@lbibitem[##1]##2{\item[\@biblabel{##1}\hfill]\if@filesw
    {\let\protect\noexpand\immediate\write\@auxout{\string\bibcite{##2@S}{##1}}}\fi\ignorespaces}}
\makeatother

\begin{document}
\bstctlcite{IEEEexample:BSTcontrol}
\setcounter{dbltopnumber}{1}
\setcounter{topnumber}{1}

\title{Nonlinear Optical Processing With Reconfigurable Optofluidic Random Lasers}

\author{Bahad{\i}r Utku Kesgin, Eren Akyol, Murat Ku{\c{s}}cu, and U{\u{g}}ur Te{\u{g}}in%
\thanks{This work was supported by the Scientific and Technological Research Council of T\"urkiye (T\"UB\.ITAK) under Grant 122C150. \emph{(Corresponding author: U{\u{g}}ur Te{\u{g}}in.)}}%
\thanks{The authors are with the Department of Electrical and Electronics Engineering, Ko\c{c} University, 34450 Istanbul, T\"urkiye (e-mail: utegin@ku.edu.tr).}}

\maketitle

\begin{abstract}
Optical computing harnesses the parallelism of light for machine learning, but nonlinear functions that are necessary for neural networks remain difficult to realize optically. Random lasers draw their feedback from multiple scattering, so many lasing modes with random spatial profiles compete for one shared gain medium. Here, we show that this mode competition acts as a nonlinear medium for optical computing. Our processor is an optofluidic random laser, a dye solution flowing through a structured microchannel and pumped by a sub-nanosecond microchip laser. Input images are written as phase-only holograms that shape the pump at constant pump energy, so the data reshape the gain landscape rather than the emitted light. We first show analytically that pump--mode overlaps act as fixed random weights and that mode competition in a random laser acts as a nonlinear computing medium. We then show experimentally that the random laser yields high accuracies, on par with digital neural networks, in tasks ranging from remote sensing to biomedical image classification. With only a trained linear readout, the laser outperforms the same readout of the raw input on remote-sensing and material-texture classification and matches a deep residual network on breast ultrasound images. Our approach also enables all-optical classification by recognizing the spectral fingerprint of each class. Since the flowing dye renews the gain and the chip and the fluid set the modes, these results open a route to self-renewing and reconfigurable photonic neural networks.
\end{abstract}


\section{Introduction}
\IEEEPARstart{O}{ptical} computing has emerged as a promising alternative to electronic hardware for machine learning, offering intrinsic parallelism, high speed and low energy consumption~\cite{wetzstein2020inference,mcmahon2023physics}. Optical neural networks perform linear operations natively in diffractive layers in free space and in fibers~\cite{lin2018all,mengu2020analysis,zhou2021large,kesgin2025fiber}, integrated photonic circuits~\cite{shen2017deep,feldmann2021parallel,xu202111tops,ashtiani2022chip}, homodyne detectors~\cite{hamerly2019large} and complex media that project data randomly in a single pass, as in extreme learning machines~\cite{saade2016random,pierangeli2021photonic,huang2006extreme}, or are trained in situ~\cite{carpinlioglu2025genetically,kilinc2026self,ekec2026holographic}. A neural network also needs a nonlinearity, and realizing it optically remains a central challenge.

Physical nonlinearities have been harnessed for optical computing in many systems. Semiconductor lasers with delayed feedback, coupled laser networks and multimode Fabry--Perot lasers serve as reservoirs~\cite{lukovsevivcius2009reservoir,brunner2013parallel,rohm2020reservoir,bogris2021fabry}, second-harmonic generation has been trained as a deep physical neural network~\cite{wright2022deep}, and nonlinear waves such as solitons, rogue waves and shocks learn from data~\cite{marcucci2020theory,kesgin2026optical}. Multimode fibers combine high-dimensional mixing with Kerr nonlinearity and chaotic dynamics~\cite{tegin2021scalable,kesgin2025photonic,kesgin2024implementing,eslik2026recurrent,oguz2025training}, and even multiple scattering of linear light can act as a nonlinear processor~\cite{yildirim2024nonlinear}. Recently, a multimode fiber laser cavity was shown to process data through gain saturation of the intracavity field~\cite{eslik2026multimode}. In these systems, the nonlinearity acts on the light itself. A gain medium shared by many lasing modes offers a different nonlinearity, in which the input decides which modes lase.

Random lasers are such a medium. They draw their feedback from multiple scattering rather than mirrors~\cite{lawandy1994laser,cao1999random,wiersma2008physics}, so many modes with random spatial profiles compete for one shared gain medium~\cite{tureci2008strong,andreasen2011modes,ge2010steady}, and their lasing is distinguished from amplified spontaneous emission by spectral and threshold signatures~\cite{sapienza2019determining}. Since the modes are selected by where the gain is, shaping the pump controls which modes lase. Adaptive wavefront shaping has made random lasers single-mode and directional and has tuned the spectra of network lasers~\cite{bachelard2012taming,bachelard2014adaptive,hisch2013pump,saxena2022sensitivity}, and the low spatial coherence of random lasers has enabled speckle-free imaging~\cite{redding2012speckle}. Recently, a semiconductor network laser was used for few-shot image classification from its emission spectra~\cite{ng2026fewshot}. A random laser whose gain medium can be exchanged, which is encoded at constant pump energy and whose competition is described by an analytic model, would make random lasers programmable and predictable computing layers.

Optofluidics, the fusion of microfluidics and optics~\cite{psaltis2006developing}, provides lasers with liquid gain media. A flowing dye renews itself continuously, which suppresses photobleaching~\cite{gersborghansen2007bleaching}, and an optofluidic random laser was demonstrated by pumping a dye flowing through a structured microchannel whose fabrication disorder provides the multiple scattering~\cite{bhaktha2012optofluidic}. In such a laser, the structure fixes the modes and the dye fixes the gain, and either can be exchanged without rebuilding the device. Whether such a laser can be programmed as a computing layer, and how its mode competition transforms an input, has not been studied.

Here, we report an optofluidic random laser as a reconfigurable nonlinear optical processor. Rhodamine~6G in ethanol flows through a polydimethylsiloxane (PDMS) microchannel structured as a serpentine and is pumped by a sub-nanosecond microchip laser at 515~nm. The input is written as a phase-only hologram on a spatial light modulator (SLM) that forms the pump stripe. Phase modulation redistributes the pump light rather than discarding it, so every input receives the same pump energy and the whole image is encoded in a single hologram. The data therefore reshape the gain landscape, and the random laser turns this landscape into a competition among its modes. A camera and a spectrometer record the emission, and only a linear readout is trained.

We derive an analytic model of this layer, in which pump--mode overlaps act as fixed random weights and the pulsed race between modes yields a lasing threshold multiplied by a softmax across modes, which reduces to a rectified linear network with lateral inhibition in the steady-state limit. We test the processor on image classification tasks from remote sensing, materials and medicine, with the same linear readout applied to the laser output and to the raw input. The laser raises the accuracy over the raw input by 11.1 percentage points on coffee crop scenes and by 27.0 points on material textures, and reaches 82.7\% on breast ultrasound, on par with ResNet-18. Reading the class directly from one spectral band of the emission, without trained weights, beats the majority class on breast ultrasound and reaches 3.6 times chance on the ten textures. These results show that the mode competition of a random laser can serve as a self-renewing and reconfigurable nonlinear layer for photonic neural networks.

\section{Nonlinear Processing in a Gain-Modulated Random Laser}\label{sec:theory}

\begin{figure*}[t]
\centering
\includegraphics[width=\textwidth]{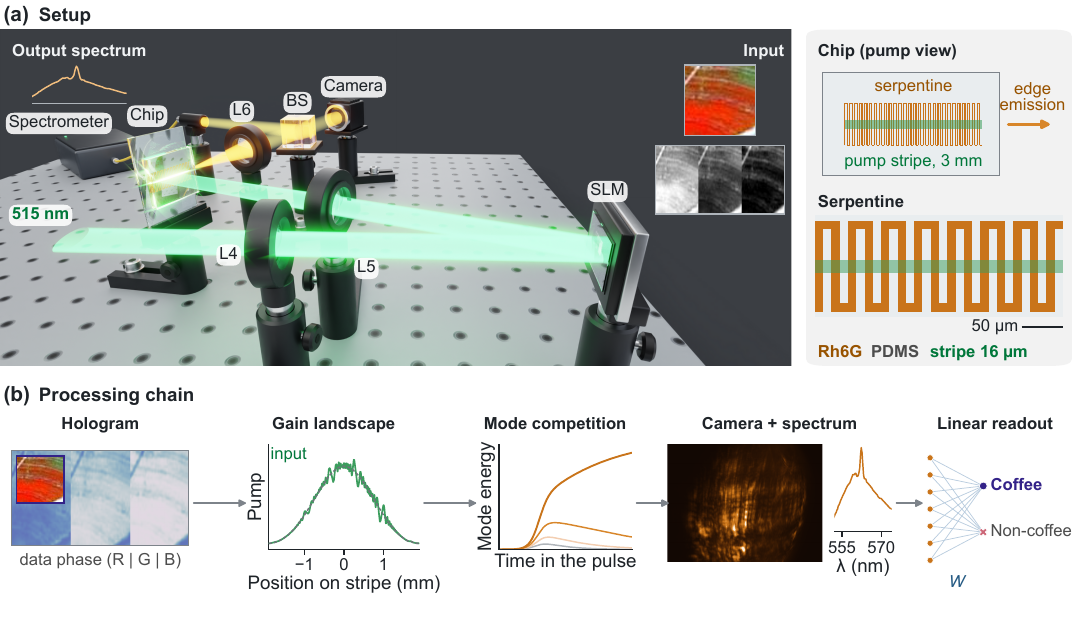}
\caption{Optofluidic random laser as a nonlinear optical processor. (a) Experimental setup. The SLM writes the input as phase onto the pump, L5 forms the pump stripe along the dye-filled serpentine, and the edge emission is split between a far-field camera and a spectrometer. Insets, phase pattern and measured spectrum for one coffee-scene input. Right, the chip and a to-scale detail of the serpentine. (b) Processing chain: data phase, pump along the stripe at constant energy (simulated), mode competition, measured emission and linear readout.}
\label{fig:setup}
\end{figure*}

Fig.~\ref{fig:setup} shows the processor and its processing chain (Supplementary Notes~1 and 3--8). Data never modulates the emitted light directly. It shapes where the dye has gain, and the random laser turns this gain landscape into a nonlinear competition among its modes.

An input $x$ is written as a phase pattern $\varphi_x$ on top of the fixed phase $\varphi_0$ that focuses the pump into the stripe. The pump intensity on the chip is
\begin{equation}
P(X,Y;x) = \Big|\, \mathcal F\big\{A_0\, e^{\,i[\varphi_0 + \varphi_x]}\big\} \Big|^2,
\label{eq:pump}
\end{equation}
where $A_0$ is the beam amplitude on the SLM, $X$ and $Y$ run along and across the stripe, and $\mathcal F$ is the Fourier transform performed by the lens~\cite{goodman2017fourier}.

Each pump pulse ($\approx$500~ps) is much shorter than the $\approx$4~ns fluorescence lifetime of Rh6G~\cite{magde2002fluorescence}, so the excitation accumulates over the pulse without decaying. Until the lasing modes build up, the excited fraction follows the local fluence and saturates as $n=1-e^{-F/F_\mathrm{sat}}$, which sets a local gain $\gamma(\mathbf r;x)$ (Supplementary Note~3). The pulse repetition period is much longer than the lifetime, so every pulse starts from the ground state. The randomly spaced walls of the serpentine scatter light into random quasi-modes $\psi_m$ fixed by the chip~\cite{andreasen2011modes}. To first order in the gain, each mode sees the gain through its overlap with the pumped region (Supplementary Note~4),
\begin{equation}
g_m(x) = \frac{\int |\psi_m(\mathbf r)|^2\, \gamma(\mathbf r;x)\, d^3 r}{\int |\psi_m(\mathbf r)|^2\, d^3 r},
\label{eq:overlap}
\end{equation}
and lases when its modal gain $g_m$ exceeds its loss $\kappa_m$. Equation~\eqref{eq:overlap} is linear in the gain. Expanded about the operating pump, it becomes a fixed offset plus a projection of the pump profile onto a fixed weight function $W_m(\mathbf r)\propto|\psi_m(\mathbf r)|^2\,\partial\gamma/\partial F$ (Supplementary Note~4). The random mode profiles therefore act as fixed random weights applied to the input, the counterpart of a weight matrix in a neural network. These weights are set by the structure through $\psi_m$ and by the dye through $\partial\gamma/\partial F$, so exchanging the chip or the fluid draws a new layer.

All modes draw on the same excited molecules. Once the gain crosses threshold during the pulse, each mode grows from spontaneous emission at a rate set by its net gain $\tilde g_m = g_m-\kappa_m$, and the race stops when the shared gain is used up, within less than 100~ps in random lasers~\cite{soukoulis2002dynamic}. The energy emitted into mode $m$ is then
\begin{equation}
I_m(x) = \eta\, \big[E_{\mathrm{abs}}(x) - E_{\mathrm{th}}\big]_+ \, \frac{e^{\,T \tilde g_m(x)}}{\sum_n e^{\,T \tilde g_n(x)}},
\label{eq:race}
\end{equation}
where $E_\mathrm{abs}$ is the absorbed pump energy, $E_\mathrm{th}$ the threshold energy, $\eta$ the slope efficiency, $[\cdot]_+=\max(\cdot,0)$, and $T$ the build-up length, the distance light travels while the fastest mode grows from its spontaneous seed until it depletes the gain (Supplementary Note~6). Equation~\eqref{eq:race} has two properties that set what the laser contributes computationally. The prefactor is a rectifier on the total output, the lasing threshold. More importantly, the input enters a softmax across modes through the net gains, so a small change in the pump overlap changes which modes lase, not only how bright the laser is. A scalar attenuation of the pump acts only on the prefactor, whereas a change in the pump distribution acts inside the exponent. The sharpness of the softmax is set by $T\simeq\mathcal L/\max_m\tilde g_m$, where $\mathcal L\approx20$--30 is the number of e-foldings from seed to saturation. Just above threshold, $T$ is large and the competition is winner-take-most, but the output is weak and noisy, whereas far above threshold the partition becomes smoother and more linear. The model therefore predicts the strongest useful nonlinearity moderately above threshold.

In the steady-state limit the same physics gives a different but related layer. Above threshold, each lasing mode saturates the gain where its intensity is high. To first order in the intensities, as in steady-state laser theory~\cite{ge2010steady,tureci2008strong}, the threshold condition of every lasing mode becomes linear in the intensities through a cross-saturation matrix $\chi_{mn}$, which measures how much modes $m$ and $n$ share gain. Together with $I_m\ge0$ for modes below threshold, these conditions form a linear complementarity problem~\cite{cottle2009linear} whose solution on the set $\mathcal A$ of lasing modes is
\begin{equation}
\mathbf I_{\mathcal A} = \chi_{\mathcal{AA}}^{-1}\, \tilde{\mathbf g}_{\mathcal A}(x), \qquad I_m = 0 \ \ (m \notin \mathcal A),
\label{eq:lcp}
\end{equation}
which reduces to a rectifier, $I=[\tilde g]_+/\chi$, for a single mode (Supplementary Note~5). The input-to-output map is therefore piecewise linear, a rectified linear (ReLU) network with mutual inhibition, in which the off-diagonal entries of $\chi^{-1}$, negative for two modes and typically for more, let a mode that gains pump suppress the modes it overlaps. Since every pulse starts from the ground state and the modes build up from spontaneous emission within it, the race of Eq.~\eqref{eq:race} sets the shares of the modes, and Eq.~\eqref{eq:lcp} describes their competition once the gain is clamped for the rest of the pulse. Both pictures predict that the input changes the set of winning modes and not only their brightness.

Each mode leaves the channel end at its own wavelength $\lambda_m$ and with its own spatial pattern $O_m$. Since modes of different frequencies beat at hundreds of gigahertz and do not interfere over an exposure (Supplementary Note~7), the camera and the spectrometer each record a fixed linear projection of the mode energies,
\begin{equation}
\begin{aligned}
C(\mathbf r_k;x) &= \sum_m I_m(x)\, O_m(\mathbf r_k) + \varepsilon_k,\\
S(\lambda_j;x) &= \sum_m I_m(x)\, \bar O_m\, \ell(\lambda_j - \lambda_m) + \varepsilon_j,
\end{aligned}
\label{eq:readout}
\end{equation}
where $\mathbf r_k$ is camera pixel $k$, $\bar O_m$ the fraction of mode $m$ collected by the spectrometer, $\ell$ the instrument line shape and $\varepsilon$ the noise. The spectrometer separates modes only through their wavelengths. Modes closer than its resolution produce proportional columns, so the rank of the spectral readout is at most the number of occupied resolution bins. In the 10~nm lasing window at 0.5~nm resolution, even six modes, about the number of lines resolved in one spectrum, share a bin with a probability of 0.56, and 15 modes almost always do (Supplementary Note~7). The camera separates modes whose spatial patterns differ, whatever their wavelengths, so it keeps apart the modes that collide in the spectrum.

Combining Eqs.~\eqref{eq:pump}--\eqref{eq:readout}, the recorded feature vector $\mathbf z=[C;S]$ is
\begin{equation}
\mathbf z(x) = \mathbf R\, \boldsymbol\sigma\big(\mathbf W P(\cdot\,;x) + \mathbf a - \boldsymbol\kappa\big) + \boldsymbol\varepsilon,
\label{eq:layer}
\end{equation}
with $\mathbf W$ the random modal weights and $\mathbf a$ the fixed offsets of Eq.~\eqref{eq:overlap}, $\boldsymbol\sigma$ the competitive activation of Eq.~\eqref{eq:race} and $\mathbf R$ the fixed readout of Eq.~\eqref{eq:readout}. This is a nonlinear layer with fixed random weights, as in an extreme learning machine~\cite{huang2006extreme}, except that both the weights and the activation are physical. Only a linear classifier on the recorded features is trained (Supplementary Note~9).

The laser adds information only where its responses to different inputs differ by more than the shot-to-shot fluctuations of the mode race. Spontaneous-emission seeds have exponential statistics~\cite{goodman2015statistical}, so the log-ratio of two mode energies fluctuates by order unity on every shot, the variance of the logarithm of one seed being $\pi^2/6$. Averaging the energies of $N_\mathrm{sh}$ shots reduces the variance of this log-ratio to about $2/N_\mathrm{sh}$, so that with the 180 pulses recorded per image on the camera the predicted fluctuation is $\approx$0.1 (Supplementary Note~6). We measure signal and noise directly from repeated presentations, with $\Sigma_s$ the covariance of the responses across inputs and $\Sigma_n$ the covariance between repeats of the same input. The effective dimension
\begin{equation}
\Sigma_s \mathbf v_i = \lambda_i\, \Sigma_n \mathbf v_i, \qquad d_{\mathrm{eff}} = \#\{\, i : \lambda_i > 1 \,\}
\label{eq:deff}
\end{equation}
counts the independent directions in which the response varies more across inputs than between repeats of the same input. Through Cover's counting theorem~\cite{cover1965geometrical}, $d_\mathrm{eff}$ sets the capacity of a linear readout of the laser response, the number of inputs it can separate into two classes, at $2(d_\mathrm{eff}+1)$ (Supplementary Note~8). The laser defines a kernel through the correlation of its responses, and its length $d_{1/2}$, the pump displacement at which the response correlation falls halfway, should be at least the spread of encoded inputs within a class for the readout to generalize.

\begin{figure}[t]
\centering
\includegraphics[width=\columnwidth]{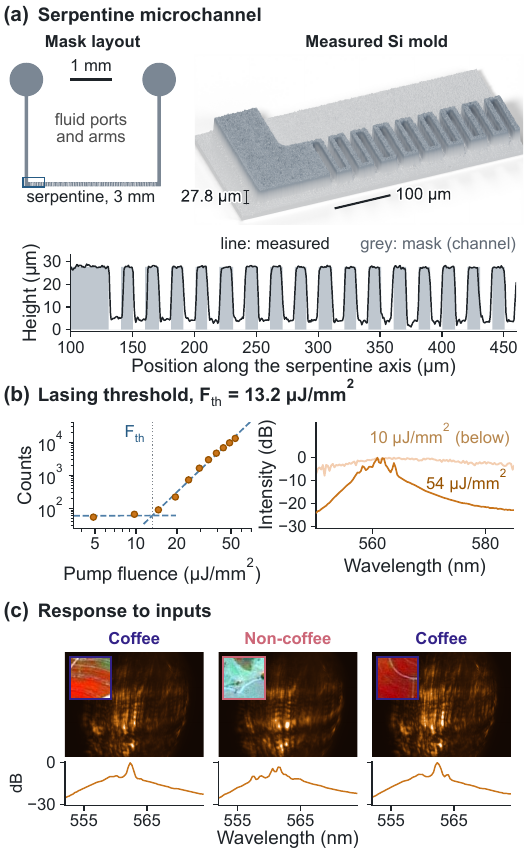}
\caption{Device and response. (a) Serpentine microchannel: mask layout, measured height map of the Si mold and height profile along the serpentine. (b) Lasing threshold: integrated spectrometer counts versus pump fluence with the two-line fit, and spectra above and below threshold. (c) Far-field camera images and spectra for three coffee-scene inputs.}
\label{fig:device}
\end{figure}

\begin{figure*}[t]
\centering
\includegraphics[width=\textwidth]{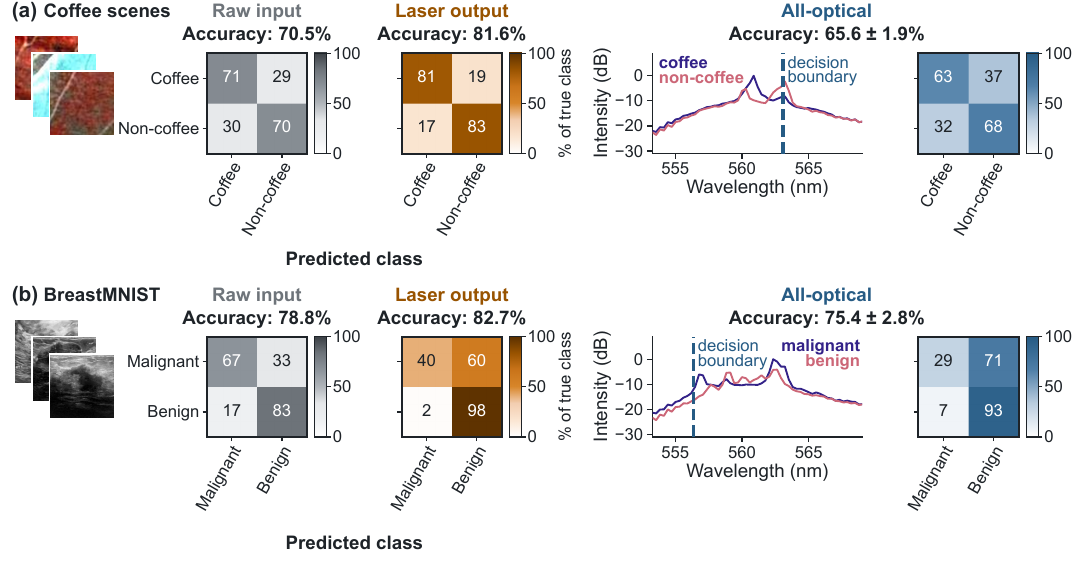}
\caption{Binary image classification. (a) Coffee scenes. (b) BreastMNIST. Left, example inputs and confusion matrices of the same linear readout on the raw input (gray) and the laser output (amber). Right, all-optical readout: spectra of one correctly classified test image per class with the decision boundary (dashed), and confusion matrix over ten random splits (blue).}
\label{fig:bench}
\end{figure*}

\section{Experimental Methods}\label{sec:methods}

\subsection{Optical Setup}
Fig.~\ref{fig:setup} shows the experimental setup. The pump source is a passively Q-switched microchip laser (Thorlabs QSL103A) emitting $\approx$500~ps pulses at 1,030~nm with a 9~kHz repetition rate. A half-wave plate (HWP), a quarter-wave plate (QWP) and a polarizing beam splitter (PBS) set the power and a linear polarization. A lens L1 ($f=750$~mm) focuses the beam into a nonlinear crystal (Thorlabs NLC07) for second-harmonic generation, with a second HWP aligning the polarization to the phase-matching axis. A lens L2 ($f=150$~mm) recollimates the beam, and a short-pass filter (Thorlabs FESH1000) removes the residual fundamental. A QWP designed for 1,030~nm, which acts as a half-wave plate at 515~nm, rotates the green polarization onto the modulation axis of the SLM. A telescope of lenses L3 ($f=8$~mm) and L4 ($f=200$~mm) expands the beam 25 times, to a 9.5~mm $1/e^2$ diameter on the SLM (Holoeye ERIS NIR-153, $1920\times1200$ pixels, 8~$\mu$m pitch, 420--1,100~nm). A lens L5 ($f=60$~mm) placed one focal length after the SLM forms the Fourier transform of the SLM field on the chip, where the stripe-forming hologram produces a pump stripe 3~mm long along the microchannel.

The chip carries a PDMS microchannel structured, as in~\cite{bhaktha2012optofluidic}, into a 3~mm long serpentine, in which a 10~$\mu$m wide channel meanders across a 100~$\mu$m width between 10~$\mu$m thick PDMS walls (Fig.~\ref{fig:device}a). Along the stripe, light therefore propagates through a randomly layered medium of 150 dye layers alternating with PDMS walls, whose interfaces provide the multiple scattering and feedback required for random lasing. In the original device, this disorder resulted from the limited accuracy of photolithography and etching. Since our process reproduces the layout more accurately, the wall positions were instead drawn randomly, as in~\cite{bachelard2014adaptive}, uniformly within $\pm0.65~\mu$m around a 40~$\mu$m period, matching the original fabrication tolerance. This disorder is of the order of the emission wavelength, so the structure, although periodic on average, is random at the optical scale. The inlet and outlet leave the closed channel ends perpendicularly, so that no fluidic structure lies on the optical axis. The mold was patterned in AZ~5214E photoresist on a silicon wafer by maskless lithography (Heidelberg Instruments $\mu$MLA) and etched by deep reactive ion etching to a depth of 27.8~$\mu$m, measured with a laser-scanning confocal microscope (Olympus LEXT; Fig.~\ref{fig:device}a). PDMS (Sylgard 184, 10:1 base to curing agent) was cast on the mold, cured at 80~$^\circ$C for 1~h, punched and plasma-bonded to a glass slide (Fig.~S6 and Supplementary Note~11). The gain medium is rhodamine~6G perchlorate (Rh6G, Sigma-Aldrich) at 2.5~mM in ethanol, driven continuously by a syringe pump at 1--5~$\mu$L/min. All benchmarks used 5~$\mu$L/min, the flow rate with the steadiest reference emission among 0, 2 and 5~$\mu$L/min (Supplementary Note~12). The random laser emits along the stripe, orthogonal to the pump axis, and leaves the chip through its edge. A lens L6 ($f=75$~mm) collimates the emission, and a 50/50 beam splitter divides it between a fiber-coupled spectrometer (Avantes AvaSpec-PCT4096CL) and a CMOS camera (Teledyne FLIR Blackfly S BFS-U3-04S2M, 12-bit) placed without a lens in the back focal plane of L6, so that the camera records the far field of the emission. The camera records a $608\times540$ pixel region of interest, binned $4\times4$, and the spectrometer records 254 pixels from 528 to 602~nm. The average pump power after the SLM was 23~mW (2.56~$\mu$J per pulse).
\subsection{Holographic Input Encoding}
The SLM displays the sum of a fixed stripe-forming phase $\varphi_0$ and a data phase $\varphi_x$ (Eq.~\eqref{eq:pump}). The stripe phase combines a cylindrical lens term that sets the stripe length, width and focus terms and a tilt that places the stripe on the channel, chosen to maximize the emission (Supplementary Note~1). Each input image is center-cropped, resampled to its native resolution (at most 400 pixels per side) and written as a phase proportional to its gray level, with a peak depth set by $\alpha=0.5$ for coffee scenes and BreastMNIST and $\alpha=0.7$ for KTH-TIPS. For KTH-TIPS, whose textures differ widely in brightness, each image is additionally scaled by one factor common to its three color channels, so that its mean phase depth equals a fixed target and every texture drives the laser above threshold. The data phase covers the active region of the SLM ($396\times742$ pixels), the part of the aperture whose modulation changes the emission. By stationary phase, each SLM row feeds one section of the stripe (Supplementary Note~1), so the R, G and B channels of color images are placed side by side along the stripe axis and each color drives its own third of the stripe, whereas grayscale images span the whole active region. Since the modulation is phase-only, the pump energy delivered to the chip is the same for every input, apart from the fixed zero order and pixel losses.

\subsection{Pump Calibration and Threshold}
To vary the pump without touching the optics, we add a sinusoidal phase grating of period 13 pixels (104~$\mu$m) across the stripe. By the Jacobi--Anger identity, a grating of modulation depth $m$ keeps a fraction $J_0(m)^2$ of the power in the stripe and diffracts the rest 0.30~mm away, onto bare PDMS outside the channel. The fluence in the stripe is then $F = J_0(m)^2 E_p/A_s$, where $E_p$ is the pulse energy measured after the SLM and $A_s=0.0477$~mm$^2$ the stripe area, which gives 53.6~$\mu$J/mm$^2$ at full power. The total power of all orders, measured at the sample plane, stays within 4\% at all depths. The threshold curve was recorded before and after the benchmarks at twelve depths evenly spaced in fluence from $m=0$ to the first zero of $J_0$ ($m=2.405$), with five presentations per level, and the threshold fluence is the crossing of two straight lines fitted to the integrated spectrometer counts in logarithmic coordinates (Supplementary Note~2). All benchmarks were acquired at full pump power ($m=0$).

\subsection{Acquisition Protocol}
Each image is shown for 0.2~s. After 0.1~s for the SLM to settle, the camera records 15 frames at 150 frames/s with a 667~$\mu$s exposure, six pump pulses per frame, and the spectrometer records 15--19 spectra with a 0.667~ms integration time. A fixed reference pattern is shown after every second input to monitor drift (Supplementary Note~12). Dark frames and spectra recorded with the pump blocked are subtracted. We use Brazilian Coffee Scenes (2 classes, 2,876 images)~\cite{penatti2015deep}, KTH-TIPS material textures (10 classes, 810 images)~\cite{hayman2004significance} and BreastMNIST at $224\times224$ pixels (2 classes, 780 images)~\cite{yang2023medmnist}.

\subsection{Features, Readout and Evaluation}
The laser and the raw input are compared with the same readout and model selection. The optical features are the mean camera frame of each image, area-pooled to $60\times60=3{,}600$ values. The digital baseline is the pattern displayed on the SLM, in gray levels and with the color panels as displayed, pooled to the same grid. Each feature is standardized with the statistics of the training images and classified with a ridge classifier~\cite{pedregosa2011scikit} (Supplementary Note~9), whose regularization is chosen among the eight decades from $10^{-2}$ to $10^{5}$ on a stratified 20\% validation slice of the training images, by the same rule for both, before the classifier is refitted on all training images. Coffee scenes are evaluated on the five folds distributed with the dataset~\cite{penatti2015deep}, BreastMNIST on its official split~\cite{yang2023medmnist}, and KTH-TIPS, which has no official split, on ten stratified 80/20 splits (mean $\pm$ standard deviation) and in stratified five-fold cross-validation. Each image is presented twice, its features are the mean of the two presentations, and both are always on the same side of a split, and the results of all datasets on the ten random splits are given in Table~S1. The signal dimension of Eq.~\eqref{eq:deff} is computed from the two presentations on the top 40 principal components of the camera features, with the covariance of the first presentations across images as the signal and half the covariance of the differences between the two presentations of each image as the noise.

\subsection{All-Optical Readouts}
As in diffractive networks~\cite{lin2018all}, the class can also be read directly from one or two detector intensities, without trained readout weights. Each rule reduces the emission to one number and assigns the class with thresholds set on the training images, a one-dimensional decision tree with at most one leaf per class. The spectral rule sums one band at the blue side of the lasing window, from its lower edge to an edge chosen on the training images, and subtracts the same band of the reference pattern interpolated to the presentation time, as a detector behind a filter balanced against a reference detector would. The lasing window is where the mean reference spectrum exceeds 5\% of its peak (556.2--566.1~nm). As controls, the same rule is applied to the mean gray level of the input image and to the presentation time. The all-optical rules are reported as mean $\pm$ standard deviation over the ten random splits.

\section{Results}\label{sec:results}

\subsection{Lasing and Response of the Optofluidic Random Laser}
The model of Section~\ref{sec:theory} rests on three conditions. The device must lase with several competing modes, the input must redistribute energy among these modes at constant pump energy, and this redistribution must exceed the noise of the laser. Fig.~\ref{fig:device} tests them in turn. Random-laser studies must first establish that the emission is lasing rather than amplified spontaneous emission~\cite{sapienza2019determining}. Under the stripe pump, the integrated spectrometer counts show a clear threshold at $F_\mathrm{th}=13.2~\mu$J/mm$^2$ before the benchmarks (Fig.~\ref{fig:device}b, Fig.~S1 and Supplementary Note~2). Above threshold, narrow lines appear on top of the broad emission from 24~$\mu$J/mm$^2$ on (Fig.~S1b), and a line at 564.09~nm has a full width at half maximum of 0.43~nm. The integrated counts grow as $F^{3.9}$ rather than linearly as in the prefactor of Eq.~\eqref{eq:race}, since more modes reach threshold as the fluence rises (Fig.~S1b). The benchmarks were acquired at full pump power, 53.6~$\mu$J/mm$^2$ or about $4.1\,F_\mathrm{th}$, where several modes compete.

The emission also responds to the hologram in both readouts. Different inputs change the camera image, a spatially incoherent sum of lasing modes, and redistribute energy among the spectral lines, while the integrated pump energy stays fixed (Fig.~\ref{fig:device}c and Fig.~S2). The third condition is limited less by the shot-to-shot noise of the mode race than by a slow drift of the laser over minutes, which robust readout layers such as the one we use can handle (Fig.~S9 and Supplementary Note~12). Displacing the stripe across its length halves the correlation of the spectra after $d_{1/2}=3.5~\mu$m and that of the camera images after $9.7~\mu$m (Fig.~S7). From the two passes, Eq.~\eqref{eq:deff} gives a signal dimension of $d_\mathrm{eff}=22$ for coffee scenes, 19 for BreastMNIST and 12 for KTH-TIPS (Fig.~\ref{fig:theory}b and Fig.~S3), so the laser response varies with the input along one to two dozen directions that rise above its own noise.

\begin{figure}[t]
\centering
\includegraphics[width=\columnwidth]{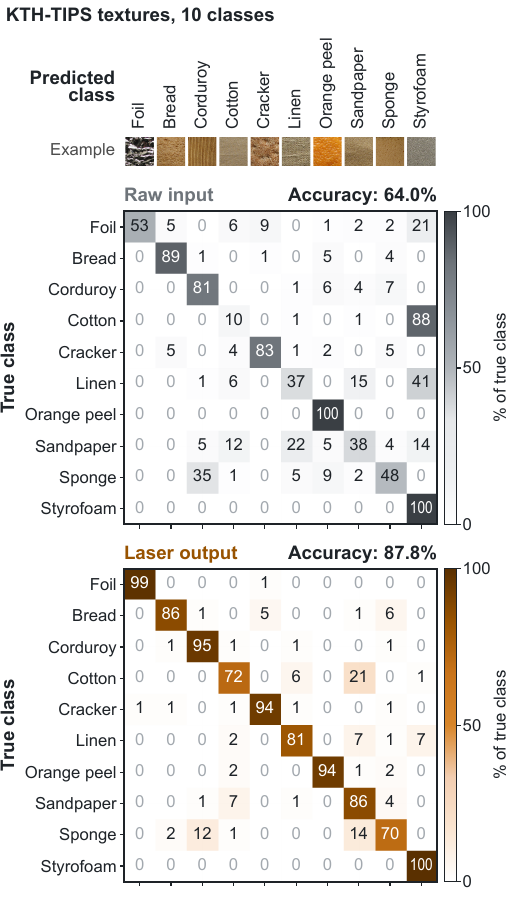}
\caption{Ten-class material texture classification (KTH-TIPS). Example inputs and confusion matrices of the same linear readout on the raw input (gray) and the laser output (amber).}
\label{fig:kth}
\end{figure}

\subsection{Image Classification}
Having established that the input reshapes the competition of the modes, we test whether this transformation helps a linear readout. Figs.~\ref{fig:bench} and~\ref{fig:kth} summarize the benchmarks. With the same readout and model selection on both sides, the laser features beat the raw input on all three tasks. On the coffee crop scenes, a remote-sensing task, the laser reaches 81.6\% against 70.5\% for the raw input over the five standard folds ($+11.1$ points; Fig.~\ref{fig:bench}a), and $81.2\pm1.2\%$ against $70.9\pm2.0\%$ over ten random splits. On the ten KTH-TIPS material textures, the camera image reaches $88.0\pm2.2\%$ against $61.0\pm3.8\%$ over ten random splits ($+27.0$ points; Fig.~\ref{fig:kth}), and 87.8\% against 64.0\% in five-fold cross-validation, in which every image is tested once. The gain comes from the textures that the raw input confuses (Fig.~\ref{fig:kth}). The raw input assigns 88\% of the cotton images to styrofoam, and with the laser the recall of cotton rises from 10\% to 72\%, that of linen from 37\% to 81\%, of sandpaper from 38\% to 86\% and of aluminium foil from 53\% to 99\%, while brown bread and orange peel lose a few points (89\% to 86\% and 100\% to 94\%). On both tasks, the laser stays ahead on every one of the 16 splits and folds (Table~S1 and Supplementary Note~10).

On BreastMNIST, the laser reaches 82.7\% on the official split, on par with ResNet-18 (83.3\%) on the MedMNIST benchmark~\cite{yang2023medmnist}, with a readout of only 3,601 trainable parameters (Table~\ref{tab:digital}). A linear readout of the raw input gives 78.8\%.

\begin{table}[t]
\caption{Comparison With Other Models}
\label{tab:digital}
\centering\footnotesize
\setlength{\tabcolsep}{3pt}
\begin{tabular}{@{}llrr@{}}
\toprule
Dataset & Model & Param. & Acc. (\%)\\
\midrule
\multirow{8}{*}{BreastMNIST} & Random laser + linear (ours) & 3,601 & 82.7\\
 & Raw pixels + linear (ours)$^{a}$ & 3,601 & 78.8\\
 & Fiber D$^2$NN + linear~\cite{kesgin2025fiber} & 3,610$^{b}$ & 82.7\\
 & MMF chaos + linear~\cite{kesgin2025photonic} & 3,600 & 83.3\\
 & LeNet-1~\cite{lecun1998gradient,kesgin2025photonic} & 3,000 & 76.6\,$\pm$\,2.4\\
 & LeNet-5~\cite{lecun1998gradient,kesgin2025photonic} & 61,000 & 80.8\,$\pm$\,1.9\\
 & ResNet-18~\cite{he2016deep,yang2023medmnist} & 11\,M & 83.3\\
 & ResNet-50~\cite{he2016deep,yang2023medmnist} & 25\,M & 84.2\\
\midrule
\multirow{6}{*}{Coffee} & Random laser + linear (ours) & 3,601 & 81.6\\
 & Raw pixels + linear (ours) & 3,601 & 70.5\\
 & CaffeNet + SVM$^{c}$~\cite{penatti2015deep} & 60\,M (4,097) & 84.8\,$\pm$\,1.0\\
 & OverFeat$_\mathrm{S}$ + OverFeat$_\mathrm{L}$$^{c}$~\cite{penatti2015deep} & 289\,M (8,193) & 83.0\,$\pm$\,2.0\\
 & OverFeat$_\mathrm{L}$ + CaffeNet$^{c}$~\cite{penatti2015deep} & 204\,M (8,193) & 79.2\,$\pm$\,1.7\\
 & OverFeat$_\mathrm{S}$ + CaffeNet$^{c}$~\cite{penatti2015deep} & 205\,M (8,193) & 79.0\,$\pm$\,1.5\\
\bottomrule
\end{tabular}\\[2pt]
\parbox{\linewidth}{\footnotesize Param.: trainable parameters; for frozen pretrained features, total parameters with the trainable ones in parentheses. Ours: BreastMNIST on the official split, coffee scenes as the mean over the five folds distributed with the dataset; both sides with the regularization chosen on validation images. $^{a}$Displayed pattern pooled to $60\times60$. $^{b}$Nine optical (fiber) parameters and a 3,601-parameter linear readout. $^{c}$ImageNet-pretrained ConvNet features (concatenated where two are listed) with a linear SVM, average class accuracy over the same five folds~\cite{penatti2015deep}.}
\end{table}

The digital models in Table~\ref{tab:digital} set the context for these numbers. On the same five folds of coffee scenes, the laser with a linear readout (81.6\%) is 3.2 points below ImageNet-pretrained CaffeNet features (60~M parameters) with an SVM (84.8\%) and above the two OverFeat$_\mathrm{L,S}$ + CaffeNet combinations (79.2\% and 79.0\%), which run networks of more than 200~M parameters and train 8,193. The laser layer is a fixed nonlinear projection followed by a linear readout trained with one closed-form solve, so its comparison partner is the linear readout of the raw input, against which every gain above is measured on the same test images (controls in Supplementary Note~10).

\subsection{All-Optical Readouts}
Because the laser redistributes energy among modes rather than only changing its brightness, part of the decision can be read directly off the emission, with no trained readout weights (Fig.~\ref{fig:bench}, right; all rules with their controls in Fig.~S4 and Supplementary Note~10). One spectral band at the blue side of the lasing window, minus the same band of the reference, classifies BreastMNIST at $75.4\pm2.8\%$, above the majority class (73.1\%). On the ten KTH-TIPS textures, whose encoding equalizes the mean phase depth of every image, the same rule reaches $35.9\pm3.5\%$, 3.6 times chance. On coffee scenes it reaches $65.6\pm1.9\%$ against 50\% chance.

\subsection{Where the Nonlinearity Comes From}
\begin{figure}[t]
\centering
\includegraphics[width=\columnwidth]{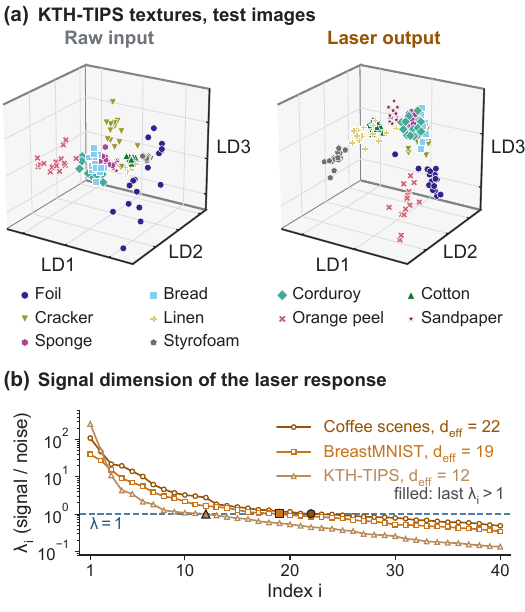}
\caption{Where the nonlinearity comes from. (a) Test-set linear discriminant projections of KTH-TIPS for the raw input and the laser output. (b) Generalized eigenvalue spectra of Eq.~\eqref{eq:deff}; filled markers, last eigenvalue above 1.}
\label{fig:theory}
\end{figure}

Fig.~\ref{fig:theory} connects the benchmarks to the model of Section~\ref{sec:theory}. Linear discriminant projections are fitted on the training images (648 images of the first fold of the five-fold cross-validation) and shown only for the 162 test images, so that they display separation that generalizes rather than overfitting of thousands of features (shrinkage LDA on the benchmark features, Supplementary Note~10). In the first three discriminant dimensions of KTH-TIPS (Fig.~\ref{fig:theory}a), the raw input sets only orange peel apart and scatters aluminium foil, while the other textures overlap; the laser output separates aluminium foil and orange peel from the rest and draws styrofoam, linen and cotton out of the group of the five remaining textures. The measured signal dimensions, $d_\mathrm{eff}=22$ for coffee scenes, 19 for BreastMNIST and 12 for KTH-TIPS, set the capacity of a linear readout of the laser response at 46, 40 and 26 inputs (Eq.~\eqref{eq:deff}; Fig.~\ref{fig:theory}b). The laser thus acts through one to two dozen noise-resolved directions that are better aligned with the classes than the pixels are, and its gain over the raw input comes from this alignment rather than from the number of features.

\section{Discussion}\label{sec:discussion}

Our results rest on one principle, writing the data into the gain and letting mode competition compute. The hologram moves pump energy across the stripe, and the random laser converts that change into a redistribution of energy among its modes. The analytic model makes this explicit. Pump--mode overlaps are a fixed random weight matrix, and the pulsed race between modes is a threshold multiplied by a softmax, which in the steady-state limit becomes a rectified linear network with lateral inhibition. The input acts inside the exponent of the softmax, so it changes which modes win rather than only how bright the laser is, and this is why a linear readout of the emission separates classes that a linear readout of the input does not.

This principle has three outcomes. First, the layer is reconfigurable without fabrication. The structure fixes the modes and the dye fixes the gain, so a different chip from the same design family, a different dye or concentration, or a different solvent draws a new set of random weights, whereas a semiconductor network laser is fixed once it is etched~\cite{ng2026fewshot}. Because the dye flows, the gain is also self-renewing: molecules bleached by the pump are carried away and replaced~\cite{gersborghansen2007bleaching}, and the flow rate offers a further control parameter of the processor. The molecular gain follows the pump pattern without carrier diffusion and depends on the pump polarization through photoselection, which adds a control that a semiconductor gain medium does not offer in the same way. Second, phase-only holography delivers the same pump energy to every input. A binary projection discards the pump light that falls on dark pixels, so the total gain varies with the image; here light is moved rather than discarded, continuous gray levels are written directly, and the whole image is encoded in one hologram instead of being raster-scanned in many shots~\cite{ng2026fewshot}. The same SLM also brings the laser above threshold and measures its threshold curve through a diffraction grating, so pump control and data encoding share one element. Third, the model turns the laser into a component with measurable figures of merit. The signal dimension measured from repeats bounds the capacity of the readout, the kernel length sets the scale of inputs that the laser treats as similar, and the softmax predicts where above threshold the nonlinearity is most useful.

In conclusion, we show that an optofluidic random laser, programmed by constant-energy holography, acts as a reconfigurable and self-renewing nonlinear layer whose computation follows from an analytic model of mode competition. Its emission also carries part of the decision directly, since one spectral band read against a reference classifies without trained weights, a first step towards replacing the electronic readout with a few detectors. Exchanging the chip or the fluid redraws the layer, and the same model indicates how to tune it through the pump, opening a route to physical processors whose weights are set by liquids. Writing the data into a shared gain rather than into the light is not limited to random lasers, and it can make mode competition the activation of other optical processors with gain, from multimode fiber lasers to coupled laser networks~\cite{eslik2026multimode,rohm2020reservoir}.

\section*{Acknowledgments}
This work was supported by T\"UB\.ITAK under Grant 122C150.

\section*{Data Availability}
The data underlying the figures of this article are openly available in Zenodo~\cite{kesgin2026zenodo}. Other data are available from the corresponding author upon reasonable request.

\setbiblabelwidth{10}
\bibliographystyle{IEEEtran}
\bibliography{references}

\clearpage
\onecolumn
\setcounter{section}{0}\setcounter{subsection}{0}
\setcounter{equation}{0}\setcounter{figure}{0}\setcounter{table}{0}
\renewcommand{\thesection}{\arabic{section}}
\renewcommand{\thesubsection}{\thesection\Alph{subsection}}
\renewcommand{\theequation}{S\arabic{equation}}
\renewcommand{\thefigure}{S\arabic{figure}}
\renewcommand{\thetable}{S\arabic{table}}
\renewcommand{\figurename}{Supplementary Figure}
\renewcommand{\tablename}{Supplementary Table}
\setcounter{topnumber}{3}\setcounter{totalnumber}{4}
\setlength{\parindent}{0pt}
\setlength{\parskip}{0.5em}
\bstctlcite[@auxoutS]{IEEEexample:BSTcontrol}

\begin{center}
{\Large \textbf{Supplementary Material for}}\\[0.3em]
{\Large \textbf{Nonlinear optical processing with reconfigurable optofluidic random lasers}}\\[0.6em]
\textbf{Bahad{\i}r Utku Kesgin, Eren Akyol, Murat Ku\c{s}cu, U\u{g}ur Te\u{g}in$^{*}$}\\[0.3em]
Department of Electrical and Electronics Engineering, Ko\c{c} University, \.{I}stanbul 34450, T\"{u}rkiye\\[0.3em]
\textit{$^{*}$utegin@ku.edu.tr}
\end{center}

\snote{Holographic pump shaping}\label{S:sec:holo}

\ssubnote{Fourier holography}
In the chip plane, $\xi\equiv X$ runs along the stripe and $\eta\equiv Y$ across it. The SLM sits in the front focal plane of a lens of focal length $f=60$~mm (L5 in Fig.~1a of the main text), so the pump field at the chip is the Fourier transform of the SLM field $A_0e^{i\varphi}$, evaluated at the spatial frequencies $(\xi,\eta)/(\lambda_p f)$ (Eq.~(1) of the main text)~\citeS{goodman2017fourier}. The SLM is pixelated with pitch $p_\mathrm{SLM}=8~\mu$m, so the field is replicated with period $\lambda_p f/p_\mathrm{SLM}=3.86$~mm under a pixel envelope; the unmodulated zero order is measured, not modeled.

\ssubnote{Stripe preset}
The fixed phase combines a cylindrical term of focal length $f_s$ (stripe length), a width term $\Phi_w$, a focus term $\Phi_d$ and a tilt that places the stripe at $(\xi_0,\eta_0)$:
\begin{equation}
\varphi_0(u,v) = -\frac{\pi u^2}{\lambda_p f_s} - \frac{\pi \Phi_w v^2}{\lambda_p} - \frac{\pi \Phi_d (u^2+v^2)}{\lambda_p} + \frac{2\pi}{\lambda_p f}(\xi_0 u + \eta_0 v).
\label{S:eq:preset}
\end{equation}
A ray through SLM row $u$ is deflected by the cylindrical term, so across the illuminated aperture $D$ the focus spreads into a line of length $L=Df/|f_s|$. With $D=9.5$~mm and $f_s\approx190$~mm, $L=3.0$~mm. The preset was chosen to maximize the emission and kept fixed for all measurements.

\ssubnote{Stationary phase: which SLM row feeds which part of the stripe}
Along the stripe, the Fourier integral is dominated by the rapidly varying cylindrical phase, $\Psi(u) = -\pi u^2/(\lambda_p f_s) - 2\pi u\xi/(\lambda_p f)$. Setting $d\Psi/du=0$ gives the stationary point~\citeS{born1999principles}, and the band of rows that contributes is where $\Psi$ stays within about $\pi$ of its stationary value, $|\Psi''|\,\delta u^2/2\simeq\pi$. Each stripe position $\xi$ is therefore fed by a band of rows of width $\delta u$ around $u^*$:
\begin{equation}
u^* = -\frac{f_s}{f}\,\xi, \qquad \delta u \simeq \sqrt{\lambda_p |f_s|}\approx0.31~\text{mm}.
\label{S:eq:statphase}
\end{equation}
This map is why the R, G and B panels of a color image are placed side by side along $u$: each color then drives its own third of the stripe. The stripe of length $L$ holds $L/(\lambda_p f/D)=D^2/(\lambda_p|f_s|)\approx920$ diffraction-limited spots, and a smooth, ray-mapped pattern can steer $D/\delta u\approx30$ segments of it independently.

\ssubnote{Encoding and constant pump energy}
The data phase is $\varphi_x(u,v)=\alpha\pi\,\tilde x(u,v)$ inside the active region, where $\tilde x\in[0,1]$ is the image resampled to the panel, $\alpha=0.5$ for coffee scenes and BreastMNIST and $\alpha=0.7$ for KTH-TIPS (main text, Methods). Since $|e^{i\varphi}|=1$, Parseval's theorem gives $\iint P\,d\xi\,d\eta=(\lambda_p f)^2\iint|A_0|^2\,du\,dv$ for every input~\citeS{goodman2017fourier}, so the total pump power is the same for every input, apart from the fixed zero order and pixel losses.

\ssubnote{SLM-only attenuation}
A sinusoidal phase grating across the stripe expands, by the Jacobi--Anger identity~\citeS{goodman2017fourier}, into diffraction orders $q$ at positions $\eta_q$ that carry power fractions $J_q(m)^2$:
\begin{equation}
e^{\,i m \sin(2\pi v/\Lambda)} = \sum_{q=-\infty}^{\infty} J_q(m)\, e^{\,2\pi i q v/\Lambda}, \qquad \eta_q = \frac{q\lambda_p f}{\Lambda}, \qquad \frac{P_q}{P_{\mathrm{tot}}} = J_q(m)^2 .
\label{S:eq:jacobi}
\end{equation}
The stripe keeps $J_0(m)^2$. With $\Lambda=13$~px $=104~\mu$m, the first copies land 0.30~mm away, on bare PDMS outside the channel.

\ssubnote{Pump energy and fluence}
The pump power measured after the SLM is $P_\mathrm{avg}=23$~mW at $f_\mathrm{rep}=9$~kHz, so the pulse energy is $E_p=P_\mathrm{avg}/f_\mathrm{rep}=2.56~\mu$J. With the stripe area $A_s=0.0477$~mm$^2$ (3~mm by 16~$\mu$m), the stripe fluence is $\bar F=J_0(m)^2E_p/A_s$, which is 53.6~$\mu$J/mm$^2$ at full power, the setting of all benchmarks. A power meter at the sample plane, which collects all diffraction orders, reads 23.4~mW without the grating and between 96\% and 100\% of this value at the other eleven grating depths of the threshold curve. The grating therefore conserves the total power and only diffracts the fraction $1-J_0(m)^2$ out of the stripe, as Eq.~\eqref{S:eq:jacobi} requires.

\snote{Threshold and response of the laser}\label{S:sec:threshold}

\begin{figure}[!htb]
\centering
\includegraphics[width=\textwidth]{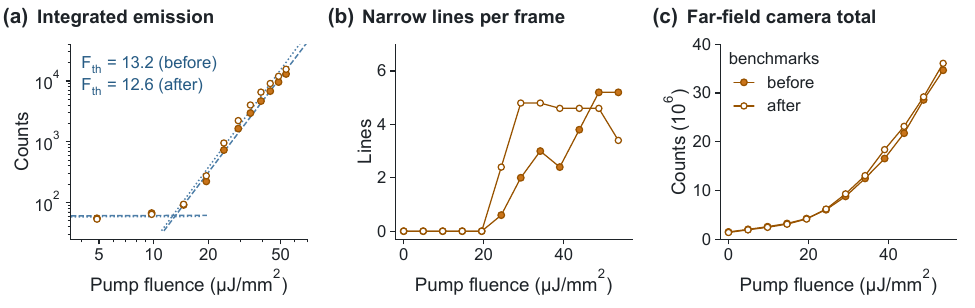}
\caption{\textbf{Threshold before and after the benchmarks.} Filled, before; open, after. \textbf{a}, Integrated spectrometer counts versus stripe fluence with two-line fits. \textbf{b}, Narrow lines per spectrometer frame. \textbf{c}, Total counts of the far-field camera.}
\label{S:fig:threshold}
\end{figure}

\begin{figure}[!htb]
\centering
\includegraphics[width=\textwidth]{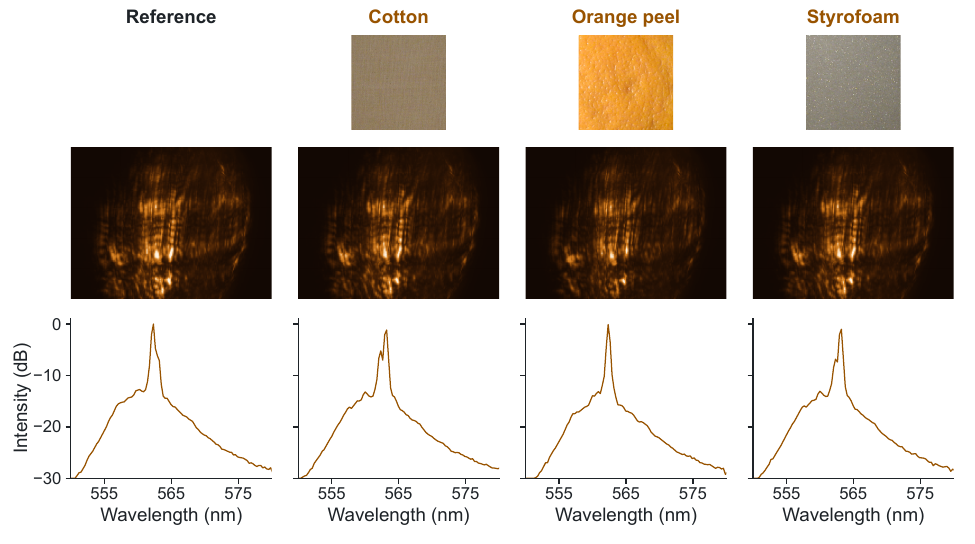}
\caption{\textbf{Response to different inputs at constant pump energy.} Reference pattern and three KTH-TIPS inputs (top), far-field camera images (middle) and spectra (bottom).}
\label{S:fig:examples}
\end{figure}

\SFig~\ref{S:fig:threshold} compares two threshold curves recorded with the SLM-only attenuation before the benchmarks (main text, Fig.~2b) and after them. Each curve has twelve levels evenly spaced in fluence from 0 to 53.6~$\mu$J/mm$^2$ (grating depths $m=2.405$ to 0), with five presentations per level. The three lowest levels stay at the background of the integrated spectrometer counts; above them, the counts grow as a power of the fluence. One straight line in logarithmic coordinates is fitted through the three lowest levels (slope 0.01; the level at the zero of $J_0$ enters at its residual fluence of $10^{-8}~\mu$J/mm$^2$) and one through the nine highest (slope 3.9 before and 4.0 after the benchmarks). Their crossing gives $F_\mathrm{th}=13.2~\mu$J/mm$^2$ before and 12.6~$\mu$J/mm$^2$ after the benchmarks, so that full pump is $4.1\,F_\mathrm{th}$ and $4.2\,F_\mathrm{th}$: the threshold moved by 5\% over the two and a half hours of the benchmarks. Narrow lines appear in the spectrum from 24.4~$\mu$J/mm$^2$ on, above the kink of the integrated counts, with at most 5.2 lines per frame before and 4.8 after the benchmarks, while the total far-field camera counts rise smoothly and agree between the two curves. \SFig~\ref{S:fig:examples} shows the camera images and spectra for the reference and three inputs of different classes. \SFig~\ref{S:fig:spectra} repeats the spectra of the main-text figures, which are shown in dB there, on a linear scale next to the same dB scale.

\snote{Gain of the dye from the rate equations}\label{S:sec:dye}

We treat Rh6G as a two-level system with excited fraction $n(\mathbf r,t)$. Pump absorption excites molecules, and spontaneous decay (lifetime $\tau_f$) and stimulated emission into the lasing modes, net of their reabsorption, de-excite them~\citeS{svelto2010principles}:
\begin{equation}
\frac{\partial n}{\partial t} = \frac{\sigma_a(\lambda_p)\, I_p(\mathbf r,t)}{h\nu_p}\,(1-n) - \frac{n}{\tau_f} - \frac{v_g}{V}\sum_m q_m(t)\, |\psi_m(\mathbf r)|^2 \big[\sigma_e(\lambda_m)\, n - \sigma_a(\lambda_m)(1-n)\big] ,
\label{S:eq:rate}
\end{equation}
where $I_p$ is the pump intensity, $q_m$ the photon number in mode $m$ and $V$ the mode normalization volume. The pulse ($\approx$500~ps) is much shorter than $\tau_f\approx4$~ns~\citeS{magde2002fluorescence}, so spontaneous decay removes only a few percent of the excitation during the pulse, and until the lasing modes build up the stimulated term is negligible. With the pump fluence $F(\mathbf r,t)=\int^t I_p\,dt'$, the first term then integrates to a saturable excitation,
\begin{equation}
n(\mathbf r;x) = 1 - e^{-F(\mathbf r;x)/F_{\mathrm{sat}}}, \qquad F_{\mathrm{sat}} = \frac{h\nu_p}{\sigma_a(\lambda_p)} .
\label{S:eq:sat}
\end{equation}
The 111~$\mu$s between pulses is much longer than $\tau_f$, so every pulse starts from the ground state. The excitation produces a local gain at the emission wavelength, net of ground-state reabsorption~\citeS{svelto2010principles},
\begin{equation}
\gamma(\mathbf r,\lambda;x) = N_0\big[\sigma_e(\lambda)\, n(\mathbf r;x) - \sigma_a(\lambda)\big(1 - n(\mathbf r;x)\big)\big], \qquad \ell_a = \frac{1}{\sigma_a(\lambda_p)\, N_0} .
\label{S:eq:gain}
\end{equation}
With $\sigma_a(515~\mathrm{nm})\approx3\times10^{-16}$~cm$^2$, from the absorption spectrum of Rh6G in ethanol~\citeS{taniguchi2018database}, and $N_0=1.5\times10^{18}$~cm$^{-3}$ (2.5~mM), $F_\mathrm{sat}\approx13~\mu$J/mm$^2$ and the pump penetrates $\ell_a\approx22~\mu$m. At the benchmark fluence, $\bar F/F_\mathrm{sat}\approx4$ and $n\approx0.98$, so the stripe is close to full excitation and the input acts mainly through the shape of the excited region.

\textbf{Pump polarization.} The pump excites dipoles preferentially along its polarization, so the gain depends on the angle between the pump and emission polarizations until molecular rotation randomizes it. With the anisotropy $r(t)=r_0e^{-t/\tau_\mathrm{rot}}$ and $r_0=0.4$ for parallel absorption and emission dipoles, the gain ratio for parallel and perpendicular emission is $(1+2r)/(1-r)$, which is 3 at $t=0$~\citeS{lakowicz2006principles}. The Stokes--Einstein--Debye estimate $\tau_\mathrm{rot}=\eta_\mathrm{v}V_\mathrm{mol}/k_BT$, with the viscosity $\eta_\mathrm{v}\approx1.1$~mPa\,s of ethanol and a molecular volume $V_\mathrm{mol}\approx0.6$~nm$^3$, gives $\tau_\mathrm{rot}\approx0.15$~ns~\citeS{lakowicz2006principles}, comparable to the pulse and the build-up time, so the threshold is lower when the pump is polarized parallel to the lasing polarization. Since the SLM modulates a single polarization, the pump polarization on the chip is fixed, and its orientation relative to the lasing polarization is a further parameter of the gain.

\snote{Quasi-modes, modal gain and threshold}\label{S:sec:modes}

Without gain, the scattering channel supports quasi-modes $\psi_m$, solutions of the Helmholtz equation with outgoing boundary conditions~\citeS{andreasen2011modes}. Their complex frequencies $\omega_m=\omega'_m-i\Gamma_m/2$ encode leakage, with loss per unit length $\kappa_m=\Gamma_m/v_g$. Gain adds a negative imaginary part to the permittivity. For high-$Q$ modes, whose fields are nearly real so that $\psi_m^2\simeq|\psi_m|^2$ in the perturbation integrals of open systems, first-order perturbation theory~\citeS{lalanne2018light} gives, with the intensity gain $\gamma=-\omega\,\mathrm{Im}\,\epsilon/(c\,n_r)$ of a medium of index $n_r$,
\begin{equation}
\mathrm{Im}\,\delta\omega_m \simeq \frac{v_g}{2}\, \frac{\int \gamma\, |\psi_m|^2\, d^3 r}{\int |\psi_m|^2\, d^3 r} = \frac{v_g}{2}\, g_m ,
\label{S:eq:pert}
\end{equation}
so the mode intensity grows at the rate $v_g(g_m-\kappa_m)$ and lases when $g_m(x)=\kappa_m$. This is Eq.~(2) of the main text.

\textbf{Modes as random weights.} The local fluence is $F=E_pP/\iint P\,dA$. Expanding $\gamma(F)$ to first order about the operating pump $\bar P$ and inserting it in Eq.~\eqref{S:eq:pert}, the modal gain becomes a fixed offset plus a projection of the pump profile onto a fixed weight function:
\begin{equation}
g_m(x) \simeq a_m + \int W_m(\mathbf r)\, P(X,Y;x)\, d^3 r, \qquad W_m(\mathbf r) = \frac{|\psi_m(\mathbf r)|^2}{\int |\psi_m|^2 d^3 r}\, \frac{\partial\gamma}{\partial F}\Big|_{\bar P}\, \frac{E_p}{\iint P\, dA} .
\label{S:eq:weights}
\end{equation}
The weights are set by the scatterer positions through $\psi_m$ and by the dye through $\partial\gamma/\partial F$. Replacing the chip or the fluid redraws them; this is the sense in which the processor is reconfigurable. Since the stripe is close to saturation (\SNote~\ref{S:sec:dye}) and $\partial\gamma/\partial F=N_0(\sigma_e+\sigma_a)e^{-F/F_\mathrm{sat}}/F_\mathrm{sat}$ falls with the fluence, the weights are largest at the edges of the excited region, and most sensitive to where the pump boundary lies.

\snote{Steady-state competition: a piecewise-linear layer}\label{S:sec:lcp}

Above threshold, each lasing mode saturates the gain where its intensity is high. For a homogeneously broadened medium with saturation intensity $I_\mathrm{sat}$~\citeS{svelto2010principles},
\begin{equation}
\gamma(\mathbf r) = \frac{\gamma_0(\mathbf r)}{1 + \sum_n |\psi_n(\mathbf r)|^2 I_n / I_{\mathrm{sat}}} \simeq \gamma_0(\mathbf r)\Big[1 - \sum_n \frac{|\psi_n(\mathbf r)|^2 I_n}{I_{\mathrm{sat}}}\Big].
\label{S:eq:satgain}
\end{equation}
The expansion is first order in the intensities, the same approximation as first-order steady-state ab initio laser theory~\citeS{ge2010steady,tureci2008strong}, and the same saturable-gain form as in our fiber laser cavity model~\citeS{eslik2026multimode}. Inserting Eq.~\eqref{S:eq:satgain} into the threshold condition of every lasing mode gives a linear relation between net gains and intensities through the cross-saturation matrix
\begin{equation}
\tilde g_m(x) - \sum_n \chi_{mn} I_n = 0 \quad (m \text{ lasing}), \qquad \chi_{mn} = \frac{1}{I_{\mathrm{sat}}}\, \frac{\int |\psi_m|^2 |\psi_n|^2 \gamma_0\, d^3 r}{\int |\psi_m|^2\, d^3 r} .
\label{S:eq:chi}
\end{equation}
Modes below threshold have zero intensity and must not be able to grow. Together, these conditions form a linear complementarity problem~\citeS{cottle2009linear},
\begin{equation}
I_m \ge 0, \qquad \tilde g_m(x) - \sum_n \chi_{mn} I_n \le 0, \qquad I_m\Big[\tilde g_m(x) - \sum_n \chi_{mn} I_n\Big] = 0 .
\label{S:eq:lcp}
\end{equation}
On the active set $\mathcal A$ of lasing modes the solution is linear, $\mathbf I_{\mathcal A}=\chi_{\mathcal{AA}}^{-1}\tilde{\mathbf g}_{\mathcal A}(x)$, and every other mode is zero; a single mode reduces to a rectifier, $I=[\tilde g]_+/\chi$. The map is therefore piecewise linear: a ReLU network with mutual inhibition, where the off-diagonal entries of $\chi^{-1}$, negative for two modes since $\chi$ is positive and typically for more, let a mode that gains pump suppress the modes it overlaps. The solution is unique when $\chi$ is a P-matrix, whose principal minors are all positive~\citeS{cottle2009linear}. By Eq.~\eqref{S:eq:chi}, with $\gamma_0>0$ over the pumped region where the modes concentrate, $\chi$ is a positive diagonal matrix times the Gram matrix of the functions $|\psi_m|^2\sqrt{\gamma_0}$, which is positive definite when the mode intensity profiles are linearly independent over that region. Every principal minor of the product is a product of positive diagonal entries and a positive principal minor of the Gram matrix, so $\chi$ is a P-matrix.

\snote{Pulsed competition: threshold times softmax}\label{S:sec:softmax}

Every pulse starts from the ground state, and once the gain crosses threshold the modes build up within the pulse, in less than 100~ps in random lasers~\citeS{soukoulis2002dynamic}. Each mode grows from a spontaneous-emission seed at a rate set by its net gain~\citeS{svelto2010principles},
\begin{equation}
\frac{dq_m}{dt} = v_g\big[g_m(t) - \kappa_m\big]\, q_m + \beta_m R_{\mathrm{sp}}(t),
\label{S:eq:growth}
\end{equation}
and through the stimulated term of Eq.~\eqref{S:eq:rate} the growing modes drain the shared excitation.

\textbf{Linear stage.} While the photon numbers are small, the gain stays at the value the pump set, and each mode grows exponentially from its seed, $q_m(t)\simeq q_m^{(0)}e^{\,v_g\tilde g_m(x)t}$.

\textbf{Depletion.} Growth stops when the total photon number reaches $q_\mathrm{sat}$, the number that the energy stored above threshold can supply. This happens at a common time $t_d$ for all modes that share the gain, when the leading mode has grown from its seed to $\approx q_\mathrm{sat}$. With $T=v_g t_d$,
\begin{equation}
\sum_m q_m(t_d) = q_{\mathrm{sat}}, \qquad T \simeq \frac{\ln\!\big(q_{\mathrm{sat}}/q^{(0)}\big)}{\max_m \tilde g_m} \equiv \frac{\mathcal L}{\max_m \tilde g_m},
\label{S:eq:T}
\end{equation}
where a seed of about one photon and an output between 1~nJ and 1~$\mu$J, $q_\mathrm{sat}=E_\mathrm{out}/h\nu_l\approx3\times10^{9}$--$3\times10^{12}$, give $\mathcal L\approx22$--29 e-foldings. After $t_d$ the net gains are pinned near zero, and the modes keep the shares they reached, with the clamped gain shared as in \SNote~\ref{S:sec:lcp}. The extracted energy is the absorbed energy above threshold times the slope efficiency, $E_\mathrm{out}=\eta[E_\mathrm{abs}-E_\mathrm{th}]_+$, with $\eta\le\eta_\mathrm{fl}\nu_l/\nu_p$ bounded by the fluorescence quantum yield $\eta_\mathrm{fl}\approx0.95$~\citeS{magde2002fluorescence} and the Stokes ratio~\citeS{svelto2010principles}, and sharing $E_\mathrm{out}$ in proportion to $q_m(t_d)$ gives Eq.~(3) of the main text, with the seeds absorbed into the mode weights:
\begin{equation}
I_m(x) = E_{\mathrm{out}}(x)\, \frac{q_m^{(0)}\, e^{\,T \tilde g_m(x)}}{\sum_n q_n^{(0)}\, e^{\,T \tilde g_n(x)}} .
\label{S:eq:softmax}
\end{equation}

\textbf{Mode-partition noise.} The seeds come from spontaneous emission into single modes and therefore have exponential statistics, with unit coefficient of variation~\citeS{goodman2015statistical}. The logarithm of an exponential variable has variance $\pi^2/6$, so by Eq.~\eqref{S:eq:softmax} the log-ratio of two mode energies fluctuates with variance $\pi^2/3$, of order unity, on every shot. The detectors average the mode energies, not their logarithms, over $N_\mathrm{sh}$ independent shots, so each averaged energy has a relative variance of at most $1/N_\mathrm{sh}$, and to first order the log-ratio of two averaged energies has a variance of at most about $2/N_\mathrm{sh}$. With the $N_\mathrm{sh}=180$ pulses recorded per image on the camera (two presentations of 15 frames of six pulses), the standard deviation of a mode log-ratio per image is $\approx\sqrt{2/180}\approx0.1$.

\snote{Readout by the camera and the spectrometer}\label{S:sec:readout}

\textbf{Linear readout.} Two modes separated by $\delta\lambda$ beat at $c\,\delta\lambda/\lambda^2$, about 100~GHz for 0.1~nm, so their interference term averages out over the nanosecond emission and the much longer exposure, and the detectors record the sum of the mode intensities. Both readouts of Eq.~(5) of the main text are therefore linear in the mode energies, with the columns $O_m(\mathbf r_k)$ for the camera and $\bar O_m\ell(\lambda_j-\lambda_m)$ for the spectrometer. Modes within one resolution bin give proportional spectrometer columns, so the rank of the spectral readout is at most the number of occupied bins $B_\mathrm{occ}$, whereas the camera separates these modes whenever their spatial patterns differ.

\textbf{How often modes collide.} Treat the $M$ mode wavelengths as uniform over $B=\Delta\lambda_g/\delta\lambda$ bins. A bin stays empty with probability $(1-1/B)^M$, and the probability that no two modes share a bin is the birthday product~\citeS{feller1968introduction}:
\begin{equation}
\mathbb E[B_{\mathrm{occ}}] = B\Big[1 - \Big(1 - \frac{1}{B}\Big)^{M}\Big], \qquad \Pr(\text{no collision}) = \prod_{k=1}^{M-1}\Big(1 - \frac{k}{B}\Big) \simeq e^{-M(M-1)/2B} .
\label{S:eq:birthday}
\end{equation}
For the 10~nm lasing window of the reference spectrum (556.2--566.1~nm) and $\delta\lambda=0.5$~nm, close to the 0.43~nm width of the narrowest measured line, $B=20$. Six modes, about the number suggested by the at most 5.2 lines resolved per frame (\SNote~\ref{S:sec:threshold}), occupy $\mathbb E[B_\mathrm{occ}]\approx5.3$ bins and share a bin with probability 0.56; for 15 modes, the no-collision probability is $6\times10^{-4}$. Collisions are therefore common, so the spectrum alone cannot resolve every mode, whereas the camera can. This is consistent with the measurements, in which the spectrum alone stays below the raw input on all three datasets (main text, Section~IV-B).

\snote{Noise, effective dimension, capacity and smoothness}\label{S:sec:deff}

\textbf{Signal and noise.} Each repeat of input $x$ is a mean response plus mode-partition, detection and drift noise. The signal covariance $\hat\Sigma_s$ is the covariance of the first presentations across the $N$ inputs, and the noise covariance follows from the differences between the two presentations, whose covariance is twice that of the noise, with Ledoit--Wolf-type shrinkage towards a scaled identity~\citeS{ledoit2004well}:
\begin{equation}
\hat\Sigma_n = \frac{1}{2N}\sum_{i=1}^{N}\big(\mathbf z_i^{(1)} - \mathbf z_i^{(2)}\big)\big(\mathbf z_i^{(1)} - \mathbf z_i^{(2)}\big)^{\top}, \qquad \hat\Sigma_n \leftarrow (1-\beta)\,\hat\Sigma_n + \beta\,\frac{\mathrm{tr}\,\hat\Sigma_n}{p}\,\mathbb I ,
\label{S:eq:noise}
\end{equation}
with the shrinkage $\beta$ regularizing the inverse of $\hat\Sigma_n$ in Eq.~(7) of the main text. We compute both on the top $p=40$ principal components of the camera features.

\begin{figure}[!htb]
\centering
\includegraphics[width=\textwidth]{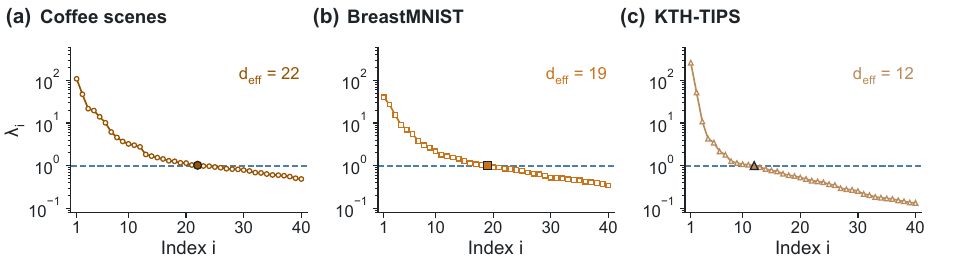}
\caption{\textbf{Signal-to-noise spectra of the laser response.} \textbf{a}, Coffee scenes. \textbf{b}, BreastMNIST. \textbf{c}, KTH-TIPS. Dashed, $\lambda=1$; filled marker, last eigenvalue above 1.}
\label{S:fig:deff}
\end{figure}

\textbf{Effective dimension and capacity.} Eq.~(7) of the main text solves the generalized eigenproblem of $(\hat\Sigma_s,\hat\Sigma_n)$; each eigenvalue is the ratio of the variance across inputs to the variance between repeats along its direction, so $\lambda_i>1$ marks a direction in which inputs differ more than repeats do (\SFig~\ref{S:fig:deff}). By Cover's counting theorem~\citeS{cover1965geometrical}, of the $2^P$ binary labelings of $P$ points in general position in $d$ dimensions, $C(P,d+1)$ are separable by a hyperplane with a bias, which is a hyperplane through the origin in $d+1$ dimensions. Exactly half of them are separable at $P=2(d+1)$, the capacity:
\begin{equation}
C(P,K) = 2\sum_{k=0}^{K-1}\binom{P-1}{k}, \qquad \frac{C(2K,K)}{2^{2K}} = \frac{1}{2}, \qquad K=d+1 .
\label{S:eq:cover}
\end{equation}

\textbf{Kernel and smoothness.} Capacity alone does not give generalization: similar inputs must also produce similar responses. The laser defines a kernel on inputs through its normalized mean responses $\hat{\boldsymbol\mu}=(\boldsymbol\mu-\bar{\boldsymbol\mu})/\lVert\boldsymbol\mu-\bar{\boldsymbol\mu}\rVert$, and its length is measured by shifting the whole stripe sideways by $\Delta s$ and fitting an empirical Gaussian decay to a floor $c_\infty$; $d_{1/2}$ is the shift at which the correlation falls halfway from 1 to $c_\infty$:
\begin{equation}
k(x,x') = \big\langle \hat{\boldsymbol\mu}(x),\, \hat{\boldsymbol\mu}(x') \big\rangle, \qquad c(\Delta s) = c_\infty + (1 - c_\infty)\, e^{-(\Delta s/\ell)^2}, \qquad d_{1/2} = \ell\sqrt{\ln 2} .
\label{S:eq:kernel}
\end{equation}
Applied to the benchmark camera features ($60\times60$, top 40 principal components, shrinkage $\beta=0.1$), Eq.~(7) of the main text gives, from the two passes of every image, $d_\mathrm{eff}=22$ for coffee scenes, 19 for BreastMNIST and 12 for KTH-TIPS (Fig.~5b of the main text). The measured $d_{1/2}$ is 3.5~$\mu$m for the spectra and 9.7~$\mu$m for the camera images (\SFig~\ref{S:fig:disp}). The laser generalizes when $d_{1/2}$ is at least the spread of encoded inputs within a class, and separates classes when $d_\mathrm{eff}$ is large.

\snote{Features and training}\label{S:sec:stats}

\textbf{Features.} For every presentation, the mean dark-subtracted camera frame ($135\times152$ stored pixels) is area-pooled to $60\times60$ (scikit-image \texttt{resize\_local\_mean}). The raw baseline is the pattern displayed on the SLM, in gray levels and with the color panels as displayed, pooled to the same grid. Each feature is standardized with the mean and standard deviation of the training images.

\textbf{Training.} Only a linear classifier on the recorded features $\mathbf z$ is trained,
\begin{equation}
\hat y(x) = \arg\max_c\, \big[\mathbf W_{\mathrm{out}}\, \mathbf z(x) + \mathbf b\big]_c,
\label{S:eq:out}
\end{equation}
with $\mathbf W_\mathrm{out}$ and $\mathbf b$ fitted by ridge regression to $\pm1$ class targets. It is a ridge classifier with one-vs-rest targets and an unpenalized intercept (scikit-learn \texttt{RidgeClassifier})~\citeS{pedregosa2011scikit},
\begin{equation}
\min_{\mathbf W_{\mathrm{out}},\, \mathbf b}\; \sum_i \big\lVert \mathbf t_i - \mathbf W_{\mathrm{out}}\mathbf z_i - \mathbf b \big\rVert^2 + \rho\lVert \mathbf W_{\mathrm{out}}\rVert_F^2 ,
\label{S:eq:ridge}
\end{equation}
solved in closed form. The regularization $\rho$ is chosen among $10^{-2},10^{-1},\dots,10^{5}$ on a stratified 20\% validation slice of the training images, by the same rule for the laser and the raw input, and the classifier is then refitted on all training images. The pooling size and the feature transform are fixed in advance, and no choice is made on test images.

\snote{Additional benchmark results}\label{S:sec:extra}

\textbf{Seed statistics.} \STab~\ref{S:tab:seeds} lists the accuracy of the laser and of the raw input on the two-pass benchmarks over ten random 80/20 splits (seeds 0--9), with the regularization chosen on validation images (as in the main text) and fixed at $\rho=1$, and on the standard split of each dataset.

\begin{table}[!htb]
\centering\small
\caption{Accuracy (\%) of the same ridge readout on the laser camera image and on the raw input, with $\rho$ chosen on validation or fixed at 1. Ten splits, mean $\pm$ standard deviation over random 80/20 splits. Standard split as in the main text.}
\label{S:tab:seeds}
\begin{tabular}{@{}lcccccc@{}}
\toprule
 & \multicolumn{2}{c}{$\rho$ on validation, 10 splits} & \multicolumn{2}{c}{$\rho=1$, 10 splits} & \multicolumn{2}{c}{Standard split}\\
\cmidrule(lr){2-3}\cmidrule(lr){4-5}\cmidrule(l){6-7}
Dataset & Laser & Raw & Laser & Raw & Laser & Raw\\
\midrule
Coffee scenes & 81.2 $\pm$ 1.2 & 70.9 $\pm$ 2.0 & 73.4 $\pm$ 1.6 & 58.7 $\pm$ 2.8 & 81.6 & 70.5\\
BreastMNIST & 79.9 $\pm$ 3.9 & 79.8 $\pm$ 4.0 & 74.0 $\pm$ 3.6 & 74.6 $\pm$ 3.4 & 82.7 & 78.8\\
KTH-TIPS & 88.0 $\pm$ 2.2 & 61.0 $\pm$ 3.8 & 89.4 $\pm$ 1.9 & 40.2 $\pm$ 4.1 & 87.8 & 64.0\\
\bottomrule
\end{tabular}
\end{table}

\textbf{Controls.} The classes were interleaved in time in both passes, and a rule that reads the class from the presentation time alone stays at chance or the majority class on every dataset (50.1\%, 72.8\% and 10.2\% for majorities of 50.0\%, 73.1\% and 10.0\%). The spectrum alone, with 254 values normalized by the reference spectrum, reaches 69.1\% on coffee scenes, 76.9\% on BreastMNIST and $50.9\pm3.4\%$ on KTH-TIPS, below the camera, which carries most of the information, as expected from the mode collisions in the spectrum (main text, Eq.~(5)).

\begin{figure}[!htb]
\centering
\includegraphics[width=\textwidth]{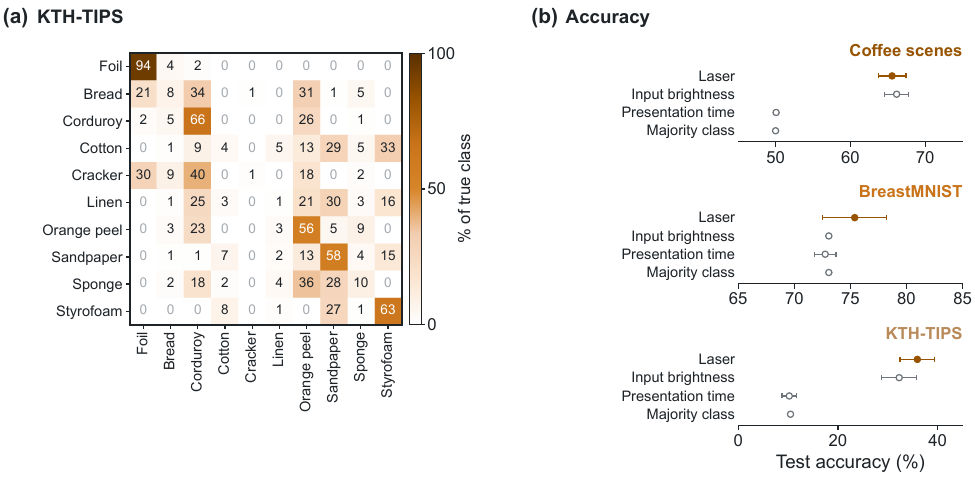}
\caption{\textbf{All-optical spectral-band readout.} \textbf{a}, KTH-TIPS confusion matrix over ten random splits. \textbf{b}, Accuracy of the rule on the laser emission, on the input brightness and on the presentation time, and of the majority class.}
\label{S:fig:allopt}
\end{figure}

\textbf{All-optical readouts.} We also tested readouts that reduce the emission to one number without trained weights, namely the total emission, the peak wavelength, the spectral centroid, the fraction of the emission in narrow lines and the emission in one spectral band, each with its thresholds set on the training images. Among these spectral rules, the reference-corrected emission in one band, used in the main text, gives the highest accuracy on all three datasets, $65.6\pm1.9$\% on coffee scenes, $75.4\pm2.8$\% on BreastMNIST and $35.9\pm3.5$\% on KTH-TIPS over ten random 80/20 splits (\SFig~\ref{S:fig:allopt}). Applied to the mean gray level of the input image, the same rule reaches $66.2\pm1.6$\%, 73.1\% and $32.3\pm3.5$\%, and applied to the presentation time it reaches 50.1\%, 72.8\% and 10.2\%, close to the majority class (50.0\%, 73.1\% and 10.0\%). Rules on one camera pixel or on the ratio of two, with the pixels chosen on the training images, reach up to $70.5\pm2.4$\%, $76.9\pm2.7$\% and $55.8\pm5.4$\%.

\begin{figure}[!htb]
\centering
\includegraphics[width=\textwidth]{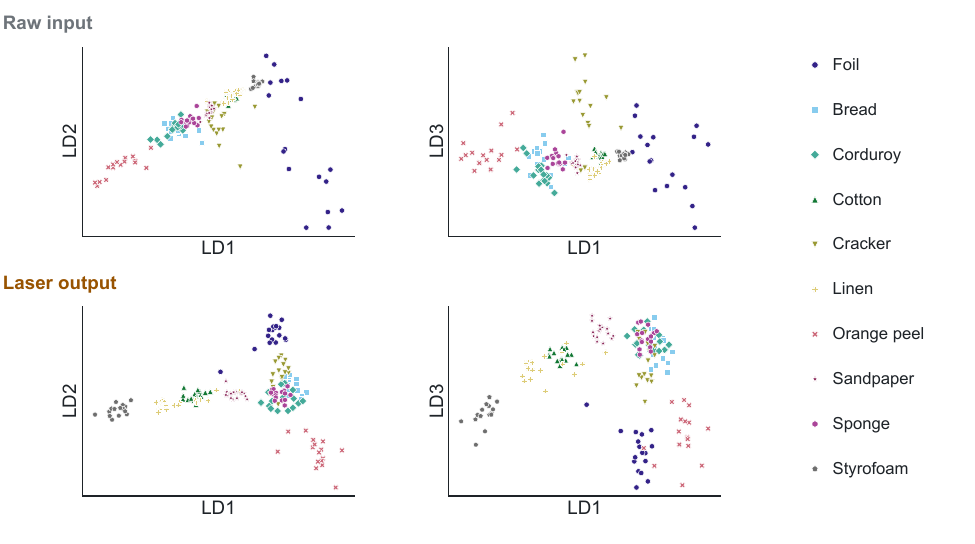}
\caption{\textbf{Test-set linear discriminant projections of KTH-TIPS.} Top, raw input; bottom, laser output. Left, first and second discriminants; right, first and third.}
\label{S:fig:lda}
\end{figure}

\textbf{Linear discriminant projections.} \SFig~\ref{S:fig:lda} shows the KTH-TIPS test images of the first cross-validation fold projected on the first three linear discriminants, fitted on the training images (scikit-learn, eigen solver with Ledoit--Wolf shrinkage), for the raw input and for the laser output (main text, Fig.~5a).

\snote{Microchannel fabrication and stripe displacement}\label{S:sec:chip}

\begin{figure}[!htb]
\centering
\includegraphics[width=\textwidth]{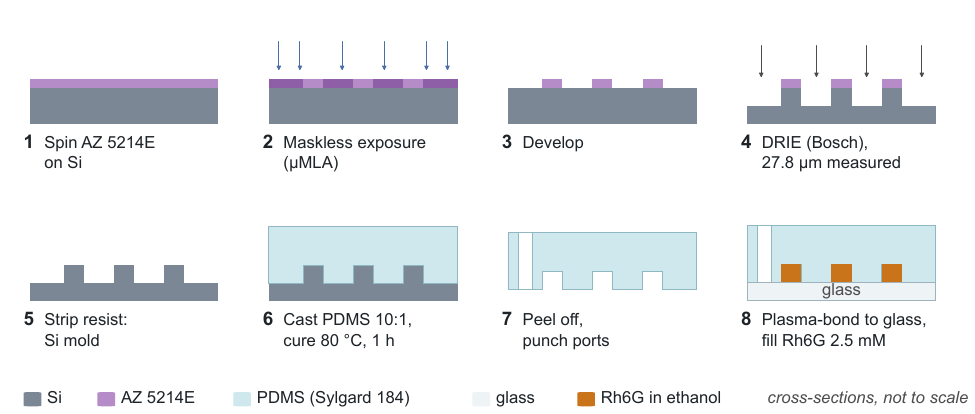}
\caption{\textbf{Fabrication of the microchannel.} Resist coating, maskless exposure, development, deep reactive ion etching, resist strip, PDMS casting, peel-off and bonding.}
\label{S:fig:fab}
\end{figure}

\begin{figure}[!htb]
\centering
\includegraphics[width=0.55\textwidth]{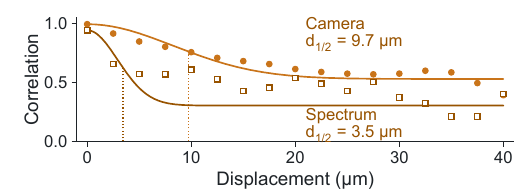}
\caption{\textbf{Kernel length of the laser response.} Correlation of the spectra (open) and the camera images (filled) versus stripe displacement, with Gaussian fits and $d_{1/2}$ (dotted).}
\label{S:fig:disp}
\end{figure}

\begin{figure}[!htb]
\centering
\includegraphics[width=\textwidth]{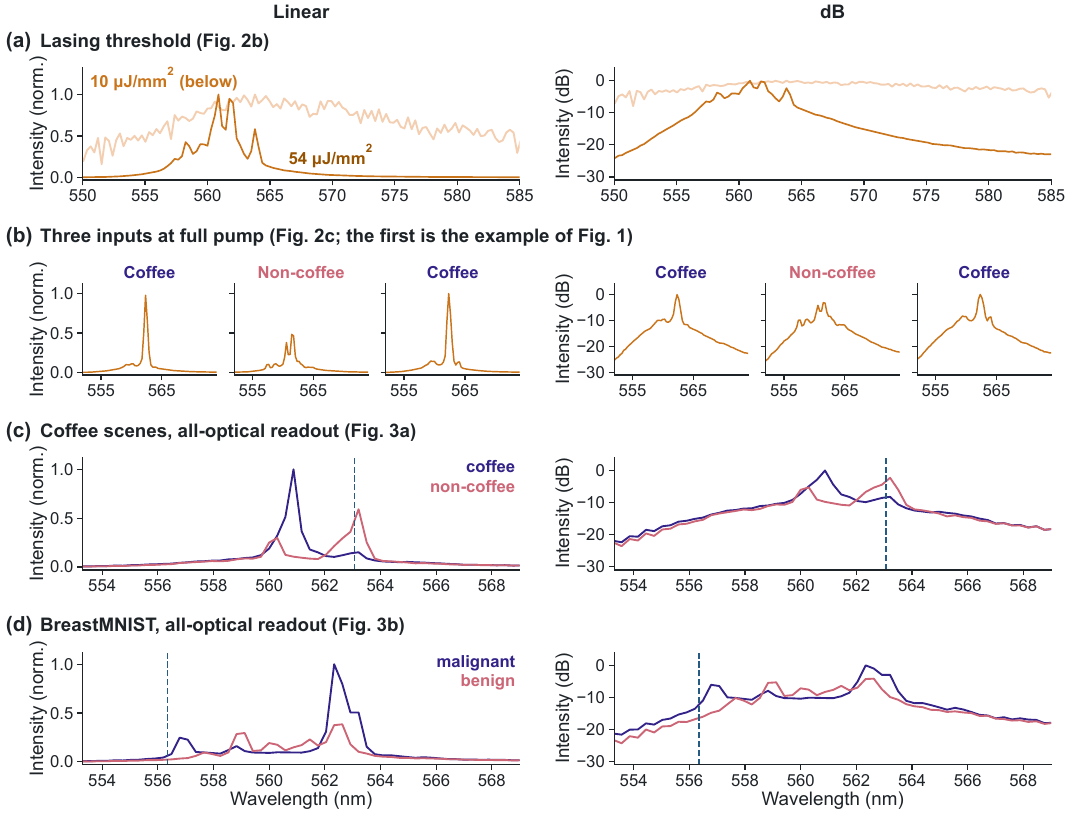}
\caption{\textbf{Spectra of the main-text figures on linear (left) and dB (right) scales.} \textbf{a}, Fig.~2b. \textbf{b}, Fig.~2c. \textbf{c}, \textbf{d}, Fig.~3.}
\label{S:fig:spectra}
\end{figure}

\SFig~\ref{S:fig:fab} summarizes the fabrication of the chip (main text, Methods). The serpentine layout was written into AZ~5214E positive photoresist on a silicon wafer by maskless lithography (Heidelberg Instruments $\mu$MLA), so that the resist between the channels was exposed and removed in development; deep reactive ion etching (Bosch process) transferred this pattern into the silicon, leaving the channels raised on the mold. The depth was measured on the stripped mold with a laser-scanning confocal microscope (Olympus LEXT, stitched scan, $0.74~\mu$m pixels). After isolated spikes were replaced by the local median (4\% of the pixels) and the etched floor was leveled, the step between the floor and the top of the mold is 27.8~$\mu$m. The scan was registered to the mask layout by cross-correlation (overlap 0.96), and the measured walls fall at the random positions of the layout (main text, Fig.~2a). The bottoms of the 10~$\mu$m wide trenches between the walls read $\approx$4~$\mu$m above the floor, a limit of the optical measurement in narrow trenches 28~$\mu$m deep rather than a property of the mold. PDMS (Sylgard 184, 10:1 base to curing agent) was cast on the mold, cured at 80~$^\circ$C for 1~h, peeled off, punched at the ports and plasma-bonded to a glass slide, and the channel was filled with the dye solution.

\SFig~\ref{S:fig:disp} shows the kernel length of Eq.~\eqref{S:eq:kernel}: the correlation of the spectra and of the camera images as the stripe is displaced across its length, with the Gaussian model and its $d_{1/2}$.

\snote{Drift of the laser response}\label{S:sec:drift}

The response of the laser to a fixed input drifts over minutes. We measured this drift at flow rates of 0, 2 and 5~$\mu$L/min, at full pump, with the reference pattern shown after every input and six fixed inputs, two from each dataset, shown in turn for 5~min at 5~$\mu$L/min and for 7~min at 0 and 2~$\mu$L/min. The spectrum and the camera image pooled to $16\times16$ are each divided by their own total, and the drift between two presentations of the same pattern is half their squared distance divided by the trace of the covariance of the inputs. A drift of 1 therefore means that two presentations of one input differ as much as two different inputs.

\begin{figure}[!htb]
\centering
\includegraphics[width=\textwidth]{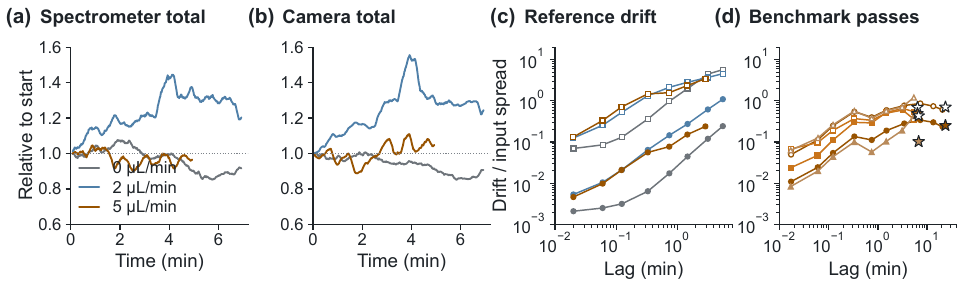}
\caption{\textbf{Drift of the laser response.} \textbf{a}, \textbf{b}, Spectrometer and camera totals of the reference at 0, 2 and 5~$\mu$L/min. \textbf{c}, Drift of the reference versus time between presentations; open, spectrum; filled, camera image. \textbf{d}, The same during the benchmark passes; stars, the same input in the two passes.}
\label{S:fig:drift}
\end{figure}

\SFig~\ref{S:fig:drift}a,b show the total counts of the reference pattern. At 5~$\mu$L/min, the spectrometer total changes by $-3$\% and the camera total by $+5$\% over the run, with fluctuations of 4.5\% and 5.8\%. Stopping the flow lowers both totals by about 10\% within 7~min, and at 2~$\mu$L/min they rise by 20\% and 26\%. All benchmarks therefore used 5~$\mu$L/min.

\SFig~\ref{S:fig:drift}c shows the drift of the reference pattern versus the time between two of its presentations, in units of the spread of the six inputs of the same run. At 5~$\mu$L/min, the camera image drifts by 0.5\% of this spread within one second and by about a quarter within 3~min. The spectrum drifts about 25 times more on short lags and exceeds the spread of the six inputs after about 20~s. Stopping the flow slows the drift of both readouts on lags of seconds, but not over minutes.

\SFig~\ref{S:fig:drift}d shows the same quantity during the benchmarks, in units of the image-to-image spread of each dataset, which is larger than that of the six inputs. The drift of the reference levels off after a few minutes. The two presentations of an input, a median of 24~min apart for coffee scenes and 6--7~min apart for BreastMNIST and KTH-TIPS, differ by 43--70\% of the image-to-image spread in the spectrum and by 10--49\% in the camera image. Averaging the two presentations suppresses the part of this difference that is not shared by the two passes, and raises the camera accuracy on coffee scenes from 79.7\% to 81.6\% (main text).

\clearpage
\setbiblabelwidth{10}
\bibliographystyleS{IEEEtran}
{\SuppBibLabels\bibliographyS{references}}

\end{document}